\documentclass[a4paper,fleqn]{cas-sc}
\usepackage[numbers,sort&compress]{natbib}
\usepackage{amsmath,amssymb,amsthm,bm}
\usepackage{booktabs,graphicx,array}
\graphicspath{{figures/}}
\usepackage{xcolor}
\newcommand{\dd}{\mathrm{d}}
\newcommand{\D}{\mathrm{D}}
\newcommand{\bu}{\bm{u}}
\newcommand{\bn}{\bm{n}}
\newcommand{\mean}[1]{\overline{#1}}
\newcommand{\rb}{\mean\rho}
\newcommand{\ub}{\mean{\bu}}
\newcommand{\Kt}{\tilde K}
\newcommand{\cb}{\mean{c^2}}
\newcommand{\ct}{\tilde c^{\,2}}
\newcommand{\ths}{\theta_s}

\newcommand{\jmp}[1]{[\![#1]\!]}

\newenvironment{pfigure}{\begin{figure}[pos=!tbp]}{\end{figure}}
\newenvironment{ptable}{\begin{table}[pos=!tbp]}{\end{table}}

\hypersetup{hidelinks}
\begin{document}
\let\WriteBookmarks\relax
\def\floatpagepagefraction{1}
\def\textpagefraction{.001}

\shorttitle{APE with a variable-density operator for combustion noise}
\shortauthors{B. Pedro-Beltran et al.}

\title[mode=title]{Acoustic perturbation equations with a variable-density operator for single-source analysis of combustion noise}

\author[1]{Borja Pedro-Beltran}
\cormark[1]
\ead{b.pedro@aia.rwth-aachen.de}
\author[1]{Zin Shahin}
\author[2]{Sohel Herff}
\author[1,3]{Matthias Meinke}
\author[1]{Dominik Krug}
\author[1,3]{Wolfgang Schr\"{o}der}
\affiliation[1]{organization={Institute of Aerodynamics and Chair of Fluid Mechanics, RWTH Aachen University},
            addressline={W\"{u}llnerstra\ss{}e 5a},
            postcode={52062},
            city={Aachen},
            country={Germany}}
\affiliation[2]{organization={J\"{u}lich Supercomputing Centre, Forschungszentrum J\"{u}lich GmbH},
            addressline={Wilhelm-Johnen-Stra\ss{}e},
            postcode={52425},
            city={J\"{u}lich},
            country={Germany}}
\affiliation[3]{organization={JARA Center for Simulation and Data Science, RWTH Aachen University},
            addressline={Seffenter Weg 23},
            postcode={52074},
            city={Aachen},
            country={Germany}}
\cortext[1]{Corresponding author}

\begin{abstract}
The acoustic perturbation equations (APE) can be used to analyze the contribution of the individual sources of a flame to the radiated noise. We show that the left-hand side of the APE-4 formulation biases this analysis. Across a flame front, the APE-4 operator enforces continuity of the mass flux and the ratio of the pressure to the mean density, whereas the physical jump conditions require continuity of the volume flux and the pressure. Therefore, a single pressure source radiates as a source of mass at the local mean density and not as a volume source. The physical jump conditions enter the APE-4 formulation only through two source terms, such that single terms cannot be interpreted separately. We replace the left-hand side of the APE-4 formulation by the classical variable-density acoustic operator, whose jump conditions are those of a contact surface. We call this formulation APE-VD (variable density). We derive its exact sources such that the complete set reproduces the pressure field of the reacting flow. The mean flow in the operator renders the equations unstable at a density front, since sound crossing the front generates vorticity, which the mean flow converts back into sound. Leaving it out of the operator removes this instability. For a lean hydrogen--air slit flame, the APE-VD formulation with the dilatation source alone reproduces the far field of a direct numerical simulation within a fraction of a decibel, whereas the APE-4 formulation with the same source overpredicts these levels by several decibels at low frequencies.
\end{abstract}


\maketitle

\section{Introduction}
The noise generated by a flame can be computed by a two-step approach, commonly referred to as a hybrid method. In the first step, a reacting-flow simulation provides source terms. In the second step, an acoustic solver propagates the noise generated by the sources. The acoustic perturbation equations (APE) of Ewert and Schr\"oder \cite{ewert2003acoustic} were derived to determine the acoustic field in the second step. Their left-hand side is a propagation operator, and the terms on the right-hand side are considered acoustic sources. Using the complete set of sources, the APE-4 equations are exact. Moreover, the linearity of the equations allows the radiated sound to be decomposed into contributions from individual source terms, which can be analyzed separately.

The APE consist of a family of equation systems, APE-1 to APE-4 \cite{ewert2003acoustic}. In APE-1 and APE-2, the sources are filtered such that they excite only sound. For vortex sound, the main sources then follow from the vortical part of the flow, and APE-2 is formulated for sources from an incompressible flow simulation. The APE-1 operator describes the propagation of sound in an irrotational, non-uniform mean flow, and APE-2 removes the hydrodynamic part of the pressure and is written for the density, the velocity, and the acoustic pressure. APE-4 keeps the APE-1 operator but avoids the filtering. To this end, the compressible flow equations are rearranged such that their left-hand side is the APE-1 operator, while all remaining terms appear as source terms on the right-hand side. APE-4 is intended for sources from compressible flow simulations. For reacting flows, Bui et al.\ \cite{bui2007acoustic} derived the APE-RF formulation, which is based on APE-2, and Geiser et al.\ \cite{geiser2014thermoacoustics} revised the APE-4 sources.

Studies using this approach found that the heat-release source alone does not, in general, reproduce the sound of a flame \cite{geiser2014thermoacoustics,pausch2019noise,pausch2020noise,herff2021analysis}. Using the APE-4 solutions, source terms of comparable magnitude were found to radiate with large phase differences \cite{pausch2019noise}, and source effects were concluded to partly cancel each other \cite{geiser2014thermoacoustics}. These findings do not concur with the classical result that a compact, low-Mach flame radiates as a source of volume whose strength is the rate of volume production \cite{thomas1966flame,hurle1968sound,dowling1992thermoacoustic}. For jump conditions at a thin, steady flame at zero Mach number, Bauerheim et al.\ \cite{bauerheim2015theoretical} showed that the term $\bu'\!\cdot\!\nabla\rb$ of the linearized mass equation is singular at the flame front and that, if integrated correctly, it makes the volume flow, rather than the mass flow, continuous. Here and in the following, the overbar denotes the time mean and the prime the fluctuation about it. The variable-density acoustic operator exhibiting this property is well established in classical acoustics \cite{bergmann1946wave}. It has also been derived for low-Mach hybrid aeroacoustics \cite{munz2007linearized}, and applied to predict sound generated by heat-release sources \cite{silva2013assessment}. In their decomposition of a reacting flow about an unsteady low-Mach-number base state, Schmitt and Pitsch \cite{schmitt2015reactive} used the momentum perturbation $\rb\bu'$ as a dependent variable, since the equations governing the velocity perturbation became unstable in regions with density gradients. In the absence of base flow and for uniform $\gamma$, their operator reduces to the variable-density acoustic operator. However, to our knowledge, the jump conditions of this operator and their effect on the analysis of single sources have not been discussed, and the operator has not been used as the left-hand side of the APE. Two elements are missing for this use. The first is an exact formulation of the sources. It is needed to reproduce the reacting flow and to identify the terms neglected by the operator, such that the effect of these terms can be measured. The second is a treatment of the mean flow that keeps the operator free from non-acoustic modes.

The formulation of the APE is based on two principles. The sources are the exact remainders of the reacting-flow equations, and the left-hand side is a pure acoustic propagation operator. We keep this construction but change the density weighting and the stiffness of the left-hand side. In addition, the mean-flow terms are moved to the sources. For a medium at rest with uniform density, the new left-hand side coincides with that of the APE-4 formulation. Therefore, the resulting formulation is still considered a member of the APE family. We call it APE-VD, where VD stands for variable density. Since the density weighting of the left-hand side is changed, a single source radiated by APE-VD acts as a source of volume at any mean density, as in the classical result for a compact flame. Therefore, its radiation can be analyzed separately.

The problem addressed here lies in the density weighting of the APE-1 operator, which the APE-4 formulation keeps. This operator multiplies the velocity with the mean density and divides the pressure by the same quantity. It was derived for non-uniform mean flows with density gradients \cite{ewert2003acoustic}. In vortex-sound applications, however, the mean density is nearly uniform, such that this weighting has no effect. Across a flame front, however, it decides how a single source radiates (Section~\ref{sec:problem}). By contrast, both the linearized Euler equations and the variable-density acoustic operator yield the physically correct jump conditions at a density front and thus avoid the problem. The same holds for APE-4 with the complete source set, which is exact. The bias therefore arises only when sound from individual APE-4 sources, or incomplete sets, propagates across a region in which the mean density changes by a large factor over a distance much smaller than the acoustic wavelength. A flame front is the typical example, but sharp gradients in composition, such as those in the free-shear layer of a hydrogen or helium jet, can have the same effect.

The paper is organized as follows. In Section~\ref{sec:problem}, the problem is identified. For a fluid at rest, the APE-4 pressure equation has the form of the linearized mass equation, with $p'/\cb$ in place of $\rho'$. Therefore, its operator contains the singular term $\cb\,\bu'\!\cdot\!\nabla\rb$, and the source $q_{e,III}$ cancels it. Consequently, a single source radiated by the APE-4 formulation acts as a source of mass at the local density, and the operator imposes a pressure jump at the flame front. This biases a single-source analysis of a flame determined by the APE-4 formulation. It also explains two findings of earlier studies. First, the heat-release source alone yields a biased prediction of the radiated sound. Second, the source terms that restore the correct jump conditions are large because they must compensate for this bias.
The analysis presented in Section~\ref{sec:solution} remedies this problem. We use the classical variable-density operator for the APE left-hand side and derive its exact sources. They are written in two forms, by the processes of the flame and by the APE-4 source terms. For mean flow along a density front, however, the equations with this operator are unstable. This instability was observed by Schmitt and Pitsch~\cite{schmitt2015reactive}. We explain its mechanism and remove it by moving the mean-flow terms to the sources. Finally, an order-of-magnitude analysis justifies the assignment of each term to either the acoustic operator or the right-hand side. It also shows which source terms are meaningful only together, and why they disappear when the source is written as the sum of the processes of the flame. Section~\ref{sec:validation} describes the solver and validates the method for canonical tests and for a lean hydrogen flame. For this flame, the dilatation source alone, radiated by APE-VD, reproduces the sound of the flame. A model based on the jump conditions predicts the APE-4 error. Using APE-VD, the individual processes of the flame can be interpreted separately, and the complete decomposition reproduces the exact solution. Conclusions are drawn in the last section.

\section{The problem: single APE-4 sources at a flame front}\label{sec:problem}
In this section, the single-source radiation determined by the APE-4 formulation \cite{ewert2003acoustic,geiser2014thermoacoustics} is compared with that of the solution of the full conservation equations. First, the acoustics of the flame region is derived from the exact pressure equation. Then, the APE-4 formulation and its sources are rewritten using the same terms. Finally, the consequences for the radiation of a single source are discussed.

\subsection{Exact pressure equation}
Consider an ideal-gas mixture of density $\rho$, pressure $p$, temperature $T$, velocity $\bu$, and mean molar mass $W$. With the universal gas constant $R$, the equation of state $\rho = pW/(RT)$ and the mass equation give $\nabla\!\cdot\bu = -\rho^{-1}\D\rho/\D t = T^{-1}\D T/\D t - p^{-1}\D p/\D t + W\,\D(1/W)/\D t$, where $\D/\D t = \partial_t + \bu\!\cdot\!\nabla$ is the material derivative. The energy equation provides $\D T/\D t$, and the species equations for the mass fractions $Y_k$ yield $\D(1/W)/\D t = \sum_k \D Y_k/\D t\,/W_k$, where $W_k$ is the molar mass of species $k$. Using $\rho c_p T = \gamma p/(\gamma-1)$, with the specific heat at constant pressure $c_p$ and the ratio of specific heats $\gamma$, the dilatation $\nabla\!\cdot\bu$ becomes
\begin{equation}
\nabla\!\cdot\bu = \ths - \frac{1}{\gamma p}\frac{\D p}{\D t},\qquad
\ths = \theta_H + \theta_M + \theta_C + \theta_E + \theta_J ,
\label{eq:divu}
\end{equation}
where the volume-source density $\ths$ consists of the five process terms
\begin{equation}
\begin{aligned}
\theta_H &= \frac{\gamma-1}{\gamma p}\,\dot q , &\qquad \theta_C &= \frac{\gamma-1}{\gamma p}\,\nabla\!\cdot(\lambda\nabla T) , &\qquad
\theta_E &= -\frac{\gamma-1}{\gamma p}\sum_k c_{p,k}\,\bm j_k\!\cdot\!\nabla T ,\\
\theta_M &= \frac{W}{\rho}\sum_k\frac{\dot\omega_k}{W_k} , & \theta_J &= -\frac{W}{\rho}\sum_k\frac{\nabla\!\cdot\bm j_k}{W_k} . &&
\end{aligned}
\label{eq:thetas}
\end{equation}
The quantity $\dot q = -\sum_k h_k\dot\omega_k$ is the heat-release rate, where $h_k$ is the specific enthalpy and $\dot\omega_k$ the production rate of species $k$. Furthermore, $\bm j_k$ is the diffusive mass flux and $c_{p,k}$ the specific heat of species $k$, and $\lambda$ is the thermal conductivity. The five terms represent heat release, molar change, heat conduction, enthalpy transport by diffusion, and redistribution of moles by diffusion. Viscous heating is neglected. In the low-Mach limit of reacting flow, the thermodynamic pressure is uniform in space \cite{majda1985derivation}. Linearization about a mean flame at this uniform mean pressure results in the linearized low-Mach equations \cite{munz2007linearized}
\begin{equation}
\frac{\partial p'}{\partial t} + \Kt\,\nabla\!\cdot\bu' = \Kt\,\ths' ,\qquad
\frac{\partial \bu'}{\partial t} + \frac{1}{\rb}\,\nabla p' = 0 ,
\label{eq:lin}
\end{equation}
where $\Kt = \mean{\gamma p}$ is the stiffness. The source $\Kt\ths'$ injects volume wherever it is located, such that a compact flame radiates as a volume source into the surrounding gas \cite{thomas1966flame,dowling1992thermoacoustic}.

Equation \eqref{eq:lin} describes classical acoustic wave propagation in a quiescent medium of variable density \cite{bergmann1946wave}. It serves as the reference against which the APE-4 formulation is assessed in the remainder of this section.

\subsection{APE-4 and its sources}
In the classical form of Ewert and Schr\"oder \cite{ewert2003acoustic}, the APE-4 formulation reads
\begin{equation}
\frac{\partial p'}{\partial t} + \bar c^{\,2}\,\nabla\!\cdot\!\Big(\rb\,\bu' + \ub\,\frac{p'}{\bar c^{\,2}}\Big) = \bar c^{\,2} q_c ,\qquad
\frac{\partial \bu'}{\partial t} + \nabla\Big(\ub\!\cdot\!\bu' + \frac{p'}{\rb}\Big) = \bm q_m ,
\label{eq:ape4classic}
\end{equation}
with the sources
\begin{equation}
q_c = -\big[\nabla\!\cdot(\rho'\bu')\big]' + \frac{\rb}{c_p}\,\frac{\bar\D s'}{\bar\D t} ,\qquad
\bm q_m = -[\bm\omega\times\bu]' + T'\,\nabla\bar s - s'\,\nabla\bar T - \nabla\big[|\bu'|^2/2\big]' + [\nabla\!\cdot\bm\tau/\rho]' ,
\label{eq:ape4classicsrc}
\end{equation}
where $\bar c$ is the speed of sound of the mean flow, $s$ the entropy, $\bm\omega$ the vorticity vector, $\bm\tau$ the viscous stress tensor and $\bar\D/\bar\D t = \partial_t + \ub\!\cdot\!\nabla$. The left-hand sides of \eqref{eq:ape4classic} correspond to the APE-1 operator, while all remaining terms of the compressible flow equations appear as source terms on the right-hand side. For reacting flows, Geiser et al.\ \cite{geiser2014thermoacoustics} use the mean of $c^2$ as coefficient and formulate the source terms such that the contribution of heat release appears explicitly. This form reads
\begin{align}
\frac{\partial p'}{\partial t} + \cb\,\nabla\!\cdot\!\Big(\rb\,\bu' + \ub\,\frac{p'}{\cb}\Big) &= S_p
= q_{e,I} + q_{e,II} + q_{e,III} + q_c + q_{ce}, \label{eq:apep}\\
\frac{\partial \bu'}{\partial t} + \nabla\Big(\ub\!\cdot\!\bu' + \frac{p'}{\rb}\Big) &= \bm S_u
= q_{m,I} + q_{m,II} + q_{m,III} + q_\tau , \label{eq:apeu}
\end{align}
where the pressure source $S_p$ and the momentum source $\bm S_u$ are the exact terms of the reacting-flow equations (Table~\ref{tab:sources}). The term $q_{e,I}$ is called the dilatation source, since it is the part of the dilatation not caused by pressure changes, weighted by $\gamma p$. Its heat-release part is $q_{e,H} = [(\gamma-1)\dot q]'$. In this form, the heat release that enters \eqref{eq:ape4classic} through the entropy source $(\rb/c_p)\,\bar\D s'/\bar\D t$ appears in $q_{e,I}$. Similarly, the term $q_{m,II}$ takes the place of the entropy terms $T'\nabla\bar s - s'\nabla\bar T$ of $\bm q_m$. To first order, the two coincide for a gas of uniform composition at uniform mean pressure.

\begin{ptable}\centering
\caption{Source terms of the reacting-flow form of APE-4, eqs.~(\ref{eq:apep}, \ref{eq:apeu}). $[\cdot]'$ denotes the fluctuation about the time mean, $\rho_e = \rho - p/\cb$ the excess density, $\bm\omega$ the vorticity, and $\bm\tau$ the viscous stress.}\label{tab:sources}
\footnotesize\renewcommand{\arraystretch}{1.25}
\begin{tabular}{@{}lll@{}}\toprule
term & definition & content\\\midrule
$q_{e,I}$ & $[\gamma p\,\ths]' = [\partial_t p + \bu\!\cdot\!\nabla p + \rho c^2\,\nabla\!\cdot\bu]'$ & volume production of the flame\\
$q_{e,II}$ & $-[(c^2 - \cb)\,\nabla\!\cdot(\rho\bu)]'$ & fluctuation of the sound speed\\
$q_{e,III}$ & $[c^2\,\bu\!\cdot\!\nabla\rho - \bu\!\cdot\!\nabla p]'$ & convection of density and pressure\\
$q_c$ & $-\cb\,[\nabla\!\cdot(\rho'\bu')]'$ & non-linear mass flux\\
$q_{ce}$ & $-\cb\,\nabla\!\cdot(\ub\,\rho_e')$ & convection of the excess density\\\midrule
$q_{m,I}$ & $-[\bm\omega\times\bu]'$ & Lamb vector\\
$q_{m,II}$ & $\nabla(p'/\rb) - [\nabla p/\rho]'$ & density-weighted pressure gradient\\
$q_{m,III}$ & $-\nabla\,[|\bu'|^2/2]'$ & kinetic energy of the fluctuation\\
$q_\tau$ & $[\nabla\!\cdot\bm\tau/\rho]'$ & viscous stress\\\bottomrule
\end{tabular}
\end{ptable}

Upon linearization about the mean flame, the two sources involving the mean density gradient reduce to
\begin{equation}
q_{e,III} \to \cb\,\bu'\!\cdot\!\nabla\rb ,\qquad q_{m,II} \to -\frac{p'}{\rb^{\,2}}\,\nabla\rb .
\label{eq:firstorder}
\end{equation}
Both terms are linear in the perturbation variables. Moving them to the left-hand side turns the APE-4 formulation into \eqref{eq:lin}, with $\rb\cb$ in place of $\Kt$. Therefore, the APE-4 operator differs from the acoustic operator of the flame region in \eqref{eq:lin} by the two mean-density-gradient terms in \eqref{eq:firstorder}. To first order, these terms are canceled by the sources $q_{e,III}$ and $q_{m,II}$, which contain them.

\subsection{Consequences for a single source}
Dividing \eqref{eq:apep} by $\cb$, integrating this equation across a flame front that is thin compared with the wavelength, and considering the normal component of \eqref{eq:apeu} in the absence of a mean flow results in
\begin{equation}
\jmp{\rb\,\bu'\!\cdot\!\bn} = \int\frac{S_p}{\cb}\,\dd n ,\qquad \jmp{p'/\rb} = \int\bm S_u\!\cdot\!\bn\,\dd n ,
\label{eq:jump}
\end{equation}
where $\jmp{\cdot}$ denotes the jump across the front. If only the pressure source is retained, the second integral is zero. By contrast, the physical conditions derived from \eqref{eq:lin} are $\jmp{\bu'\!\cdot\!\bn} = \int\ths'\,\dd n$ and $\jmp{p'} = 0$, the classical conditions at a thin flame at low Mach number \cite{dowling2015combustion}.

The physical conditions follow from the motion of the front. For sound, a thin flame front is displaced by the acoustic velocity like a material interface, whereas changes of its burning rate produce volume and are part of the source $\Kt\ths'$. The propagation of the front relative to the gas changes this picture only on the order of the flame speed divided by the speed of sound. Therefore, the physical front moves with the fluid, and the normal velocity and the pressure are continuous across it, as at a contact surface. The APE-4 operator, in contrast, keeps the mass flux continuous, as if the front were held in place while the acoustic motion carried gas through it. Gas crossing the front would then change its density with every oscillation. In addition, the operator keeps $p'/\rb$ continuous, which corresponds to no physical interface.

For a source considered in isolation, these two conditions of the APE-4 operator have three consequences, which follow from either condition or from both.

First, the first condition in \eqref{eq:jump} implies that a pressure source acts as a mass source rather than as a volume source. For the heat-release source, the effective mass injection rate is the volumetric expansion rate weighted by the local mean density. Consequently, the APE-4 formulation overpredicts the strength of the source by about $\rb_s/\rho_b$, the ratio of the density at the source to that of the burnt gas.

Second, as a consequence of the second condition, the acoustic pressure on the unburnt side of the flame exceeds that on the burnt side by a factor equal to the density ratio, whereas the physical pressure is continuous. For a compact source at the flame front, APE-4 thus overpredicts the sound in the unburnt gas by this factor. If the unburnt side opens into a burner supply channel, the excess pressure drives more acoustic energy into the channel at the expense of far-field radiation. This loss increases with frequency and is accompanied by a phase shift.

Third, both conditions together lead to incorrect reflection and transmission at the front. Consider a wave that crosses a step of uniform stiffness from the cold to the hot gas, with the ratio of sound speeds $r = c_\mathrm{hot}/c_\mathrm{cold}$. Its reflection and transmission coefficients $R$ and $T$ are the amplitudes of the reflected and transmitted pressure waves divided by that of the incident wave. For the APE-4 and the physical jump conditions, they are
\begin{equation}
R_\text{APE-4} = \frac{r^3-1}{r^3+1} ,\quad T_\text{APE-4} = \frac{2r}{1+r^3} ,\qquad\qquad
R_\text{phys} = \frac{1-r}{1+r} ,\quad T_\text{phys} = \frac{2}{1+r} .
\label{eq:RT}
\end{equation}
The physical values are those of an impedance step \cite[Sec.~3.6]{pierce2019acoustics}. Thus, the APE-4 operator effectively treats the hot gas as acoustically hard instead of soft, reversing the sign of the pressure reflection coefficient from negative to positive.

When all source terms are retained, the first-order terms \eqref{eq:firstorder} of $q_{e,III}$ and $q_{m,II}$ correct all three errors, since each of them restores one physical jump condition. The term of $q_{e,III}$, $\cb\,\bu'\!\cdot\!\nabla\rb$, turns the operator $\cb\,\nabla\!\cdot(\rb\,\bu')$ of \eqref{eq:apep} into $\rb\cb\,\nabla\!\cdot\bu'$. The first condition of \eqref{eq:jump} then fixes the jump of the volume flux, as in \eqref{eq:lin}, thereby eliminating the first consequence. Similarly, the term of $q_{m,II}$, $-p'\nabla\rb/\rb^{\,2}$, turns the operator $\nabla(p'/\rb)$ of \eqref{eq:apeu} into $(1/\rb)\nabla p'$. The second jump condition thus recovers $\jmp{p'} = 0$. The pressure is continuous, the unburnt side is no longer too loud, and a supply channel takes only its physical share of the sound. This removes the second consequence. The third consequence needs both terms. Otherwise, the correct magnitude of the reflection is determined, but its sign is wrong.

Note that these terms are not sources in the standard sense. They describe the interaction of acoustic and hydrodynamic perturbations of the reacting flow with the mean density gradient. Therefore, the physical jump conditions enter the APE-4 formulation via its right-hand side. The complete source set is exact since it contains the acoustics of the front. When an individual source is considered in isolation, however, the resulting sound is propagated by the pure operator without the aforementioned corrections. The canonical test cases in Section~\ref{sec:canonical} demonstrate these effects.

\section{The solution: a variable-density operator}\label{sec:solution}
To remedy the problem of single-source radiation, we incorporate the two first-order terms involving the mean density gradient in \eqref{eq:firstorder} into the left-hand side, thereby recovering the acoustic operator in \eqref{eq:lin}. In this section, this new formulation is discussed. The operator and its exact sources are introduced, the treatment of the mean flow is described, and the order of every term is analyzed.

\subsection{Operator and exact sources}
We replace the APE-4 operator with the variable-density acoustic operator in \eqref{eq:lin} while retaining the standard APE procedure for deriving the source terms. The resulting formulation reads
\begin{equation}
\frac{\partial p'}{\partial t} + \Kt\,\nabla\!\cdot\bu' = S_p^{\mathrm{VD}} ,\qquad
\frac{\partial \bu'}{\partial t} + \frac{1}{\rb}\,\nabla p' = \bm S_u^{\mathrm{VD}} .
\label{eq:vf}
\end{equation}
Together with the exact pressure and momentum source terms, $S_p^{\mathrm{VD}}$ and $\bm S_u^{\mathrm{VD}}$, respectively, \eqref{eq:vf} defines the APE-VD formulation. For a medium at rest, the APE-4 operator can be transformed into the operator of \eqref{eq:vf} if $\rb$ and $1/\rb$ are exchanged. In detail, the variables $(p',\,\bu')$ of the APE-4 operator are replaced by $(p'/\rb,\,\rb\bu')$, and its coefficients $(\rb,\,\cb)$ by $(1/\rb,\,\Kt/\rb)$. Unlike the APE-4 operator, the operator in \eqref{eq:vf} yields the physical jump conditions at a contact surface. Moreover, a pressure source acts as a volume source irrespective of the local density. In addition, the coefficient of $\nabla\!\cdot\bu'$ must equal the physical stiffness $\Kt$. For an ideal gas, $\gamma p = \rho c^2$, and hence $\mean{\gamma p} = \rb\cb + \mean{\rho'(c^2)'}$. The APE-4 coefficient $\rb\cb$, however, neglects this covariance, which is negative in the flame brush since $\rho$ and $c^2$ vary in opposite directions. The flame brush is the band swept by the moving flame front. We quantify the difference by the stiffness ratio
\begin{equation}
\kappa = \frac{\rb\cb - \mean{\gamma p}}{\mean{\gamma p}} = -\frac{\mean{\rho'(c^2)'}}{\mean{\gamma p}} .
\label{eq:kappa}
\end{equation}
Note that this ratio is zero outside the flame brush. Within the brush, it is estimated in this study from a two-state model of a thin flame front, as in the bimodal description of premixed turbulent flames \cite{bray1977unified}. Consider a point in the brush of a thin flame front. The point lies in the burnt gas for a fraction of time $f$ and in the unburnt gas otherwise. The stiffness is taken as equal in both states, $\rho_u c_u^2 = \rho_b c_b^2$, and $\sigma = \rho_u/\rho_b$ is the density ratio. Then, $\rb = f\rho_b + (1-f)\rho_u$ and $\cb = f c_b^2 + (1-f) c_u^2$, such that
\begin{equation}
\kappa = f(1-f)\,\frac{(\sigma-1)^2}{\sigma} ,\qquad \kappa_{\max} = \frac{(\sigma-1)^2}{4\sigma}\quad\text{at } f = \tfrac12 .
\label{eq:kappamax}
\end{equation}
Equation \eqref{eq:kappamax} gives the thin-front limit. For $\sigma \approx 6$, $\kappa_{\max} \approx 1$, which corresponds to an overestimate of the stiffness by a factor of two. In a real flame brush, a point also samples intermediate states, which weaken the correlation. Therefore, $\kappa$ remains below the thin-front limit, as shown in Section~\ref{sec:flames}.

Using \eqref{eq:divu}, the exact sources on the right-hand side of \eqref{eq:vf} for the reacting flow read
\begin{equation}
S_p^{\mathrm{VD}} = \Kt\,\ths' + R_p ,\qquad R_p = \frac{\partial p'}{\partial t} - \Kt\Big[\frac{1}{\gamma p}\frac{\D p}{\D t}\Big]' ,
\label{eq:Stheta}
\end{equation}
where $R_p$ contains only pressure terms and is small relative to $\Kt\ths'$ in a compact region. Therefore, the pressure source of APE-VD can be written in two equivalent forms, the process form and the flow-variable form, which serve different purposes. The process form decomposes the source into individual physical processes of the flame, as in the APE-RF of Bui et al.\ \cite{bui2007acoustic}. It thus facilitates the physical interpretation of the radiated sound. In the flow-variable form, it is written using the APE-4 source terms, which are computed from the flow variables alone. This form thus establishes a direct link between APE-VD and APE-4 and facilitates comparison with earlier analyses. It also allows us to verify whether a given set of source terms is closed.

In process form, by \eqref{eq:divu}, the pressure source and the momentum source read
\begin{align}
S_p^{\mathrm{VD}} &= \Kt\theta_H' + \Kt\theta_M' + \Kt\theta_C' + \Kt\theta_E' + \Kt\theta_J' + R_p ,\label{eq:Sprocess}\\
\bm S_u^{\mathrm{VD}} &= q_{m,I} + q_{m,II}^{\mathrm{VD}} + q_{m,III} + q_\tau + q_{\bar u,u} .\label{eq:SuA}
\end{align}
Each process term in \eqref{eq:Sprocess} is a consistent single source. In flow-variable form, the pressure source reads
\begin{equation}
S_p^{\mathrm{VD}} = q_{e,I} + q_{e,II} + q_{e,III}^{\mathrm{VD}} + q_c + q_{ce} + q_K + q_{\bar u,p} .\label{eq:SpA}
\end{equation}
The momentum source \eqref{eq:SuA} is the same in both forms. The quantities $q_{e,III}^{\mathrm{VD}} = q_{e,III} - \cb\,\bu'\!\cdot\!\nabla\rb$ and $q_{m,II}^{\mathrm{VD}} = q_{m,II} + p'\nabla\rb/\rb^{\,2}$ are the sources $q_{e,III}$ and $q_{m,II}$ without their first-order terms \eqref{eq:firstorder}, which are now part of the operator. The term $q_K = -(\rb\cb - \Kt)\nabla\!\cdot\bu'$ is the stiffness correction. The mean-flow terms $q_{\bar u,p} = -\cb\,\nabla\!\cdot(\ub\,p'/\cb)$ and $q_{\bar u,u} = -\nabla(\ub\!\cdot\!\bu')$ are shifted from the operator to the right-hand side (Section~\ref{sec:meanflow}). The process form and the flow-variable form converge in the dilatation source. The coded $q_{e,I} = [\gamma p\,\ths]'$ equals the total volume source $\Kt\ths'$ up to the variation of $\gamma$ across the flame. Thus, $q_{e,I}$ is the only APE-4 term that can be used consistently in isolation. Similarly, $q_{e,H}$ is the flow-variable form of the heat-release term $\Kt\theta_H'$. Table~\ref{tab:forms} lists both forms term by term.

\begin{ptable}\centering
\caption{The two forms of the APE-VD sources. Process form \eqref{eq:Sprocess}: each term is one process of the flame and a consistent single source. This form is used to interpret the sound. Flow-variable form \eqref{eq:SpA}: built from the flow variables alone. The momentum source \eqref{eq:SuA} is the same in both forms. This form relates APE-VD to APE-4 and is used to check the closure of a source set. Role as in Table~\ref{tab:orders}.}
\label{tab:forms}
\footnotesize\renewcommand{\arraystretch}{1.2}
\begin{tabular}{@{}ll>{\raggedright\arraybackslash}p{8.5cm}@{}}\toprule
form & term & content and role\\\midrule
process form & $\Kt\theta_H'$ & heat release; single source\\
 & $\Kt\theta_M'$ & molar change by reaction; single source\\
 & $\Kt\theta_C'$ & heat conduction; single source\\
 & $\Kt\theta_E'$ & enthalpy transport by diffusion; single source\\
 & $\Kt\theta_J'$ & redistribution of moles by diffusion; single source\\
 & $R_p$ & pressure terms; dropped\\\midrule
flow-variable form & $q_{e,I}$ & dilatation source, $\approx \Kt\ths'$; single source\\
 & $q_{e,II}$, $q_c$, $q_{e,III}^{\mathrm{VD}}$, $q_{ce}$, $q_K$ & terms of the dilatation source in the APE-4 variables; group\\
 & $q_{\bar u,p}$ & mean flow; negligible\\\midrule
momentum, both forms & $q_{m,I}$, $q_{m,II}^{\mathrm{VD}}$, $q_{m,III}$, $q_\tau$ & Lamb vector, pressure-gradient remainder, kinetic energy, viscous stress; negligible or dropped\\
 & $q_{\bar u,u}$ & mean flow; small\\\bottomrule
\end{tabular}
\end{ptable}

\subsection{Mean flow}\label{sec:meanflow}
The present analysis assumes zero mean flow. In a real flame, the unburnt gas enters at the inflow velocity. Across a thin, steady flame front, the mass flux normal to the front is continuous. Therefore, the normal velocity increases across the flame by the density ratio. The tangential velocity does not jump across the flame front, but it varies along the front. On the flanks of a slit or conical flame, the flame front is inclined at a small angle to the oncoming flow, since the normal velocity of the unburnt gas is the flame speed, which is small compared with the inflow velocity. Hence, the unburnt gas flows nearly tangentially to the flame front, at about the inflow velocity. In the reference frame of the flame front, the tangential velocity remains unchanged across the front, while the normal velocity increases by a factor equal to the density ratio. The mean flow convects sound, and it refracts sound where the velocity varies. Both effects are on the order of the Mach number. The APE-4 formulation contains these effects in its operator via the terms $\ub\,p'/\cb$ and $\nabla(\ub\!\cdot\!\bu')$ in (\ref{eq:apep}, \ref{eq:apeu}). A direct extension of \eqref{eq:vf} to non-zero mean flow would introduce the same terms with $\ct = \Kt/\rb$ replacing $\cb$. However, this extension fails at a flame front. We therefore shift the mean-flow terms to the source side.

The choice of which mean-flow terms to retain in the acoustic operator is a modeling decision. A full linearization about a flame with nonzero mean flow yields the linearized Euler equations, which contain vorticity and entropy waves in addition to sound waves. In a hybrid method, these waves should be excluded from the operator, since the flow simulation contains them and the sources describe them. Moreover, in a non-uniform mean flow, the vorticity waves can grow as hydrodynamic instabilities, which the APE were designed to avoid \cite{ewert2003acoustic}. The APE-4 formulation does this using a momentum equation of the form $\partial_t\bu' + \nabla(\ub\!\cdot\!\bu' + p'/\rb) = \bm S_u$. Without sources, this operator generates no vorticity, such that an initially irrotational velocity field remains irrotational.

APE-VD does not retain this property. Its pressure term $(1/\rb)\nabla p'$ is generally not the gradient of a scalar, since the weight $1/\rb$ varies in space. Taking the curl of the momentum equation of \eqref{eq:vf} without sources gives
\begin{equation}
\frac{\partial}{\partial t}\,(\nabla\times\bu') = \frac{\nabla\rb\times\nabla p'}{\rb^{\,2}} .
\label{eq:baroclinic}
\end{equation}
The right-hand side vanishes only where the density and pressure gradients are parallel or where one of them is zero. Since the mean density varies only across the flame, acoustic waves incident obliquely on a flame front therefore generate vorticity through the same baroclinic mechanism as in the full flow equations. In the absence of mean flow, this vorticity does not cause a problem. Nothing convects it, such that it remains where it is generated. Moreover, the velocity it induces is part of the kinetic energy $\rb|\bu'|^2/2$ in the energy balance \eqref{eq:energy} below, which does not increase without sources. Therefore, this vorticity cannot grow.

However, this vorticity becomes problematic if the mean-flow term of the APE-4 formulation is retained in the APE-VD operator. To understand why, consider the identity for $\nabla(\ub\!\cdot\!\bu')$,
\begin{equation}
\nabla(\ub\!\cdot\!\bu') = (\ub\!\cdot\!\nabla)\,\bu' + (\bu'\!\cdot\!\nabla)\,\ub + \ub\times(\nabla\times\bu') + \bu'\times(\nabla\times\ub) .
\label{eq:identity}
\end{equation}
The first two terms on the right-hand side constitute the linearized convective acceleration, whereas the last two terms represent the linear part of the Lamb vector, which the APE-4 formulation retains in the source $q_{m,I}$. Since in the APE-4 formulation sound generates no vorticity, the term $\ub\times(\nabla\times\bu')$ provides no feedback mechanism. In APE-VD, however, the term acts on the vorticity generated by \eqref{eq:baroclinic} and feeds it back into the acoustic field. A mean flow tangential to the flame thus closes a feedback loop, in which sound generates vorticity, and vorticity generates sound. The resulting mode grows without oscillation. Since both stages of the feedback loop follow from the continuous equations, the mode is an instability of the equations themselves, independent of the discretization. Its growth rate follows from the eigenvalues of the continuous operator, as shown in Section~\ref{sec:canonical}. Schmitt and Pitsch \cite{schmitt2015reactive} observed this instability at the density gradients of a variable-density test case with base flow and attributed it to baroclinic generation of vorticity. In their case, the growth was faster at a higher base-flow Mach number. Without mean flow, however, this vorticity remains bounded, as shown below. The instability therefore requires the feedback through the mean flow.

Excluding the mean-flow terms from the operator eliminates the unstable mode. Then, the operator \eqref{eq:vf} satisfies the energy balance
\begin{equation}
\frac{\partial}{\partial t}\int\Big[\frac{p'^2}{2\Kt} + \frac{\rb\,|\bu'|^2}{2}\Big]\,\dd V = -\oint p'\,\bu'\!\cdot\!\bn\,\dd S
\label{eq:energy}
\end{equation}
for any positive $\rb(\bm x)$ and $\Kt(\bm x)$. Hence, without sources and with walls or non-reflecting boundaries, no perturbation can grow. The mean-flow terms are moved to the source side as $q_{\bar u,p}$ and $q_{\bar u,u}$ in (\ref{eq:SuA}, \ref{eq:SpA}), ensuring that the formulation remains exact for the complete source set. However, the operator no longer accounts for convection of sound by the mean flow. It will be shown in Section~\ref{sec:orders} that this changes propagation only on the order of the Mach number, which is often small in flame analyses. At higher Mach numbers, the mean-flow transport can be kept in the operator if the momentum perturbation $\rb\bu'$ is used as the variable, as in the low-Mach formulation of Schmitt and Pitsch \cite{schmitt2015reactive}. A form of this operator is
\begin{equation}
\frac{\partial p'}{\partial t} + \Kt\,\nabla\!\cdot\Big(\bu' + \frac{\ub\,p'}{\Kt}\Big) = \hat S_p ,\qquad
\rb\,\frac{\partial \bu'}{\partial t} + \nabla(\rb\,\ub\!\cdot\!\bu' + p') = \rb\hat{\bm S}_u ,
\label{eq:candidate}
\end{equation}
with the sources $\hat S_p$ and $\hat{\bm S}_u$ again given by the exact remainders, which differ from those of (\ref{eq:apep}, \ref{eq:apeu}) and (\ref{eq:SuA}, \ref{eq:SpA}). The operator contribution to $\partial_t(\rb\bu')$ is the gradient of a scalar, which excludes the feedback loop. This operator is a first-order form of the wave equation for the momentum potential that Pierce derived in the high-frequency limit \cite{pierce1990wave,lebras2022direct}. For a steady mean flow, it conserves an acoustic energy, which is positive for subsonic flow \cite{lebras2022direct,mohring1999well}. At rest, it reduces to \eqref{eq:vf}. Its accuracy at flame fronts with mean flow is not examined in this study.

\subsection{Order of the terms}\label{sec:orders}
In the preceding discussion, we identified which terms of the exact equations to retain in the operator, which to treat as sources, and which to neglect. We now justify these choices by estimating the magnitude of each term. A term linear in the perturbation can play two distinct roles. As part of the operator, it acts on the acoustic field and its magnitude is assessed relative to the other operator terms. As a source, it is evaluated from the flame motion, and its radiation is compared with that of the volume source $\Kt\ths'$. Both estimates are based on a non-dimensionalization in which each quantity is expressed as the product of its characteristic scale and a dimensionless variable of order unity, denoted by an asterisk. The prefactor of each starred expression determines the order of magnitude of the corresponding term. The results of both estimates are summarized in Table~\ref{tab:orders}. Since the operator and source terms are assessed relative to different reference quantities, they require separate scales.

To assess the operator terms, we consider a reference sound wave with angular frequency $\omega$, wavenumber $k$, and velocity amplitude $u_a$. Lengths are scaled by $1/k$ along the wave and by the flame thickness $\delta$ across the flame front
\begin{equation}
x = x^*/k\ \ \text{(along the wave)},\qquad n = \delta\,n^*\ \ \text{(across the front)},\qquad
\bu' = u_a\,\bu^*,\qquad p' = \rho c\,u_a\,p^*,\qquad \ub = U\,\ub^* .
\label{eq:scales_ac}
\end{equation}
The pressure scale follows from the momentum balance of the wave, $\rho\,\omega\,u_a \sim k\,p'$.

To assess the source terms, we take the flame motion as reference. It is characterized by the flame length $L$, the angular frequency $\omega$ of the flame motion, and the induced flow velocity $v$. The angular frequency $\omega$ is also the angular frequency of the radiated sound, whose wavenumber is $k = \omega/c$. The hydrodynamic pressure $p_h'$ of the flame motion follows from the momentum balance between the unsteady and the convective acceleration, as in the low-Mach asymptotics of reacting flow \cite{majda1985derivation}
\begin{equation}
x = L\,x^*,\qquad t = t^*/\omega,\qquad \bu' = v\,\bu^*,\qquad p_h' = \rho\,vL\,(\omega + U/L)\,p^*,\qquad \rho' = \Delta\rho\,\rho^* .
\label{eq:scales_fl}
\end{equation}
The density fluctuation is scaled by the density jump, since the passage of the flame front induces the full density change at a fixed point. The function $\rho^*$ is non-zero only within the flame brush, whose width is $a \approx AL$. The stiffness ratio $\kappa$ is non-zero in the same band.

The significance of a source term is assessed by the sound it radiates. Since the flame region is compact, it radiates a pressure source as a monopole and a momentum source as a dipole \cite{dowling1983sound}. Therefore, the reference quantities are the volume flow rate $Q$ of the volume source and the ratio of the dipole to the monopole pressure
\begin{equation}
Q = \int\ths'\,\dd V = vL\int\theta^*\,\dd V^* ,\qquad
\frac{p_\mathrm{dip}}{p_\mathrm{mono}} = \frac{|\bm F|}{\rho c\,Q},\qquad \bm F = \int\rb\,\bm S_u\,\dd V .
\label{eq:reference}
\end{equation}
Accordingly, a pressure source $S$ is assessed by comparing its equivalent volume rate $\int S/\Kt\,\dd V$ with $Q$. The integrals of the starred expressions are of order one, with two exceptions. First, a uniformly weighted divergence integrates to a flux through the boundary of the flame region and vanishes when the fluctuations are confined to that region. Second, the integral of an expression confined to the flame brush is of order $A$. The coefficients are built from the Helmholtz numbers $kL = \omega L/c$ and $k\delta$, the Mach number $M = U/c$, the density ratio $\sigma$, the relative amplitude $A$ of the volume source (the rms of $Q$ divided by $\int\mean{\ths}\,\dd V$), the stiffness ratio $\kappa$ of \eqref{eq:kappa}, and the variation $\Delta_\gamma$ of $\gamma$ across the flame.

As an example, $R_p$ contains $(1 - \Kt/\gamma p)\,\partial p'/\partial t$ and $\bu\!\cdot\!\nabla p'$. Using \eqref{eq:scales_fl}, their volume rates divided by $Q$ are
\begin{equation}
\frac{\Delta_\gamma\,\omega\,p_h' L^2}{\rho c^2\,vL} = \Delta_\gamma\,kL\,(kL + M) ,\qquad
\frac{U\,p_h' L}{\rho c^2\,vL} = M\,(kL + M) ,
\label{eq:example}
\end{equation}
which gives the corresponding entry in Table~\ref{tab:orders}. The remaining entries follow likewise.

\begin{ptable}\centering
\caption{Order of the terms for a compact, low-Mach flame. ``On sound'': magnitude relative to the kept operator terms for an acoustic wave. ``As a source'': far field against that of $\Kt\ths'$. ``Condition'': what the treatment requires. In the column ``treatment'', ``group'' marks terms that are meaningful only when radiated together (see text). Values for the flame of Section~\ref{sec:flames}: $kL \approx 0.3$ (burnt-gas sound speed), $k\delta \approx 1/300$, $M \approx 0.02$ (unburnt-gas sound speed), $\sigma \approx 6$, $\kappa$ below the thin-front limit \eqref{eq:kappamax}, $\Delta_\gamma \approx 0.1$, $A \approx 0.04$.}\label{tab:orders}
\footnotesize\setlength{\tabcolsep}{4pt}\renewcommand{\arraystretch}{1.2}
\begin{tabular}{@{}>{\raggedright\arraybackslash}p{3.6cm}>{\raggedright\arraybackslash}p{2.3cm}>{\raggedright\arraybackslash}p{2.9cm}>{\raggedright\arraybackslash}p{3.5cm}>{\raggedright\arraybackslash}p{2.3cm}@{}}\toprule
term & treatment & on sound & as a source & condition\\\midrule
$\cb\,\bu'\!\cdot\!\nabla\rb$, $-p'\nabla\rb/\rb^{\,2}$ & operator & $\frac{\sigma-1}{\sigma}\frac{1}{k\delta}$; $\mathcal O(\sigma)$ across the front & singular & $k\delta \ll 1$\\
$q_K$ & source, in the group & $\kappa\,ka$ & $\kappa$ & $\kappa\,ka \ll 1$\\
$q_{\bar u,p}$ & source, negligible & $M$ & $M(kL + M)$ & $M \ll 1$\\
$q_{\bar u,u}$ & source, small & $M$ & dipole, $(\sigma-1)M$ & $(\sigma-1)M \ll 1$\\
$R_p$ & dropped & -- & $(kL + M)(\Delta_\gamma kL + M)$ & $kL,\ M \ll 1$\\
$q_{e,I}$ ($\approx\Kt\ths'$) & single source & -- & $1$ & --\\
$q_{e,II}$, $q_c$ & group & -- & $(\sigma-1)A$ & --\\
$q_{e,III}^{\mathrm{VD}}$, $q_{ce}$ & group & -- & $\kappa + (\sigma-1)A$ & --\\
sum of the pressure terms other than $q_{e,I}$ & -- & -- & $\Delta_\gamma + (kL + M)(\Delta_\gamma kL + M)$ & --\\
$q_{m,II}^{\mathrm{VD}}$ & source, negligible & -- & dipole, $(\sigma-1)A\,(kL + M)$ & $(\sigma-1)A\,kL \ll 1$\\
$q_{m,I}$, $q_{m,III}$ & source, negligible & -- & dipole, $(\sigma-1)A\,M$ & $M \ll 1$\\
$q_\tau$ & dropped & -- & $\times 1/\mathrm{Re}$ & $\mathrm{Re} \gg 1$\\\bottomrule
\end{tabular}
\end{ptable}

Four conclusions follow from the table. First, the two terms involving the mean density gradient exceed the other operator terms by a factor of order $1/(k\delta)$ and change reflection and transmission by order one. They should therefore be retained in the operator whenever the flame front is thin relative to the wavelength.

Second, the terms removed from the operator have little effect on sound propagation. The stiffness correction changes it by order $\kappa\,ka$, and the mean-flow terms change it by order $M$. As sources, the mean-flow terms also make only a small contribution to the radiated sound. The pressure term is of order $M(kL+M)$, while the momentum term acts by the force $\int\rb\,\nabla(\ub\!\cdot\!\bu')\,\dd V = -\int(\ub\!\cdot\!\bu')\,\nabla\rb\,\dd V$. Owing to the density jump, the resulting dipole radiation is of order $(\sigma-1)M$ relative to the reference monopole. The stiffness correction, however, makes a significant contribution as a source. Within the flame, $\nabla\!\cdot\bu' \approx \ths'$, and hence $q_K \approx -\kappa\Kt\ths'$. This is of order $\kappa$ relative to the volume source, placing it in the group discussed next.

Third, the pressure terms other than $q_{e,I}$ form a group, whose individual contributions are large but largely cancel each other. This cancellation arises from the weighting of the dilatation source. In the exact pressure equation, the volume source enters as $\gamma p\,\ths$, and for an ideal gas $\gamma p = \rho c^2$. Across a flame at low Mach number, this product is nearly uniform, since the density decreases by the factor $\sigma$ while $c^2$ increases by about the same factor. The APE-4 variables split the product into its factors. The operator contains the product $\rb\cb$ of the mean values, while the sources contain the deviation of the product from this value. The fluctuation of $c^2$ appears in $q_{e,II}$, and that of $\rho$ appears in $q_c$. The convection of the density fluctuation appears in $q_{e,III}^{\mathrm{VD}}$ and $q_{ce}$. The correlation between the two factors appears in $q_K$ as the stiffness ratio \eqref{eq:kappa}. Each contribution is proportional to a fluctuation of $\rho$ or $c^2$ in the flame brush or to their correlation. It is of order $(\sigma-1)A$ or $\kappa$. Together, they restore the product, which varies only weakly. By \eqref{eq:Stheta}, their sum is $(\Kt\ths' - q_{e,I}) + R_p$, which is of order $\Delta_\gamma$. Therefore, the terms of the group are not separate processes. They are terms of the dilatation source written in the APE-4 variables and can only be radiated together. If radiated separately, each term produces a far field of its own magnitude, since the terms that cancel it are missing. The contributions $\mp\cb\,\ub\!\cdot\!\nabla\rho'$ in $q_{ce}$ and $q_{e,III}^{\mathrm{VD}}$ even cancel exactly.

Cancellation alone does not justify grouping terms together, since the acoustic contributions of distinct physical processes can also cancel. For example, the contribution from molar change partly offsets that from heat release. The distinction lies in what the terms represent. Each process term quantifies the rate of volume production associated with a specific process in the flow equations, such as heat release or conduction. By contrast, the individual terms in this group have no direct counterpart in the flow equations. Instead, they arise from the decomposition of the product $\rho c^2\ths$ in terms of the APE-4 variables. The density and the sound speed are tied together by the equation of state at the nearly uniform pressure prevailing in the flame. Moreover, the individual terms in this group depend on the mean $\cb$, a coefficient that does not appear in the APE-VD operator. Each term in this group is a well-defined field, but none represents a distinct physical mechanism. Accordingly, this group does not appear in the process form of the source, $\Kt\theta_H' + \Kt\theta_M' + \dots + R_p$.

Fourth, the momentum sources other than $q_{\bar u,u}$ are negligible for compact flames with small amplitudes. They are of order $(\sigma-1)A\,(kL+M)$ or smaller. They are therefore the first terms to reassess for louder or less compact flames. Each of the two neglected terms contains two small factors. The quantity $R_p$ is of order $(kL+M)(\Delta_\gamma kL+M)$, while $q_\tau$ is of order $1/\mathrm{Re}$ relative to the momentum terms.

\section{Validation}\label{sec:validation}
The canonical tests on a density step in Section~\ref{sec:canonical} isolate four properties: the jump conditions, position-independent source radiation, the growing mode with mean flow, and the stability of the discretization. We then assess APE-VD in its intended application using a direct numerical simulation of a lean hydrogen flame. For this flame, we analyze the radiation of individual sources, quantify the APE-4 error, and examine the contributions of individual physical processes and the complete source decomposition.

Three sets of equations are compared. The APE-4 formulation consists of the operator and the sources of (\ref{eq:apep}, \ref{eq:apeu}). The APE-VD formulation consists of the operator \eqref{eq:vf} and its exact sources, written either in process form (\ref{eq:Sprocess}, \ref{eq:SuA}) or in flow-variable form (\ref{eq:SuA}, \ref{eq:SpA}). The two forms sum to the same sources and differ only in their decomposition into individual terms. Since the canonical tests involve only the acoustic operators, the choice between the process and the flow-variable forms of the pressure source is immaterial. In the flame test, the dilatation source $q_{e,I}$ is a term of the flow-variable form, and it equals the sum of the process terms up to the variation of $\gamma$. The process terms are radiated in process form, and the complete decomposition uses the flow-variable form.

\subsection{Solver}\label{sec:solver}
The acoustic equations are solved using a nodal discontinuous Galerkin (DG) spectral-element method \cite{kopriva2009implementing} of polynomial degree 3 on a hierarchical Cartesian grid. For the temporal integration, a five-stage, fourth-order low-storage Runge--Kutta scheme \cite{carpenter1994fourth} is used. The DG solver is coupled to the finite-volume solver of the reacting flow, which is determined by a direct numerical simulation (DNS), using the direct-hybrid coupling on hierarchical Cartesian meshes \cite{schlottkelakemper2017fully}. The sources are evaluated on the finite-volume cells and projected conservatively onto the DG nodes. A further source, the residual of the projected DNS perturbation in the discrete DG operator, makes the projected DNS an exact solution of the discrete equations and serves as a reference. The stiffness is approximated by the two-state estimate $\Kt \approx \mean p\,[\gamma_b + (\gamma_u - \gamma_b)\,\xi]$, with $\xi = (\rb - \rho_b)/(\rho_u - \rho_b)$ the normalized mean density. It differs from $\mean{\gamma p}$ only by the variation of $\gamma$. The coefficients $\Kt$ and $\rb$ of the APE-VD operator weight the time derivatives at the collocation nodes, such that only the unknowns are differentiated. With quadrature-based mass lumping on hexahedral elements and their two-dimensional counterparts, weight-adjusted DG reduces to this collocation, which is energy stable for positive coefficients on conforming elements \cite{chan2017weight}. A collocated form with positive coefficients is also proven energy stable in one dimension \cite{duru2021new}. However, these proofs do not cover the hierarchical grid used in this study. In contrast to the collocated form, flux forms that place a steep coefficient inside the derivative and apply a pointwise correction rely on a discrete product rule. At the collocation nodes, this rule holds only up to aliasing errors, which split forms avoid \cite{kopriva2014energy}. These errors become large when the density changes by a factor of several within one element, which is tested in Section~\ref{sec:canonical}.

\subsection{Canonical tests}\label{sec:canonical}
The DG solver is applied to the canonical problem defined by an analytic tanh density step of uniform stiffness (Fig.~\ref{fig:step}). The runs shown in Fig.~\ref{fig:step} resolve the step with elements of size $0.008L$, where $L$ is the length unit of the tests. The first test verifies the jump conditions derived in Section~\ref{sec:problem}. A pulse crosses the step at a sound-speed ratio $r = 2.26$ (Figs.~\ref{fig:step}a,b). The APE-VD operator gives the physical reflection coefficient $-0.39$, whereas the APE-4 operator gives $+0.84$. On three grid levels and for two density ratios, each discrete operator reproduces its own prediction \eqref{eq:RT} with an error below $10^{-3}$. Therefore, the APE-4 error is due to the operator rather than the discretization.

\begin{pfigure}\centering
\includegraphics[width=\textwidth]{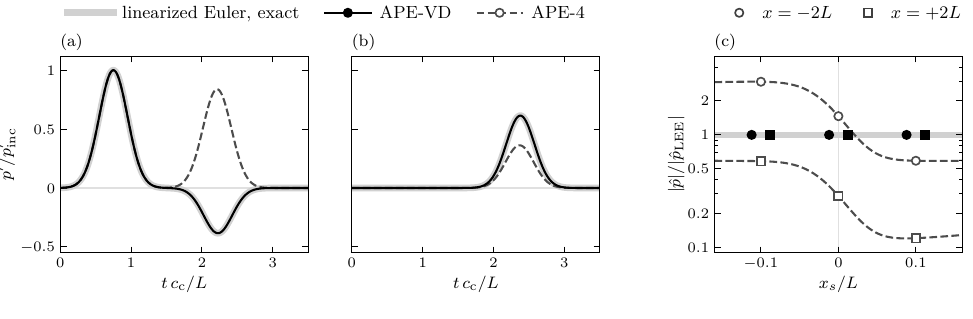}
\caption{Canonical tests on a density step at rest: sound-speed ratio $r = c_\mathrm{hot}/c_\mathrm{cold} = 2.26$ (density ratio 5.11), tanh profile of half-width $0.02L$, uniform stiffness, no mean flow. $L$ is the length unit of the tests, and $c_c$ is the cold sound speed. (a), (b) First test; (c) second test. (a) Pressure in front of the step, $x = -0.75L$, normalized by the incident peak: incident and reflected pulse. (b) Pressure behind the step, $x = 2L$: transmitted pulse. (c) Amplitude of a harmonic source at position $x_s$, at $x = -2L$ (circles) and $x = +2L$ (squares), relative to the exact linearized-Euler amplitude for the same source. Lines: one-dimensional frequency-domain solutions of each operator; markers: DG solver, those of APE-VD displaced by $\pm0.012L$ such that the two microphones do not overlap.}\label{fig:step}
\end{pfigure}

The second test verifies that in APE-VD a pressure source injects volume rather than mass. The same harmonic source is placed in the cold gas, on the step, and in the hot gas (Fig.~\ref{fig:step}c). Using the APE-VD operator, it radiates the same amplitude at all three positions within 0.6\,\%. The DG result agrees with a one-dimensional frequency-domain solution of the same operator within the accuracy of that solution. Using the APE-4 operator, the amplitude follows the local density and changes between the cold and hot gases by nearly the full density ratio.

The third test adds the mean-flow terms of the APE-4 formulation to the APE-VD operator for a mean flow tangential to the step. A perturbation is inserted, and it grows exponentially. The growth rates were predicted before the runs from the eigenvalues of the continuous operator for a plane front. Measured and predicted rates agree within 1\,\% for two wavelengths and two mean velocities, on a front that is resolved and aligned with the grid. No growth occurs when the mean-flow terms are treated as sources, without tangential mean flow, or when APE-4 is used.

The fourth test concerns the discretization alone. It considers fronts at rest, thinner than one element and tilted relative to the grid, at the density ratio 6.1 used below. The flux form grows when the front is thinner than approximately half an element. The collocated form remains bounded for all fronts tested, down to one fifth of an element, and its discrete energy does not increase.

\subsection{Lean hydrogen slit flame}\label{sec:flames}
The flame test uses a two-dimensional DNS of an unforced lean hydrogen--air flame on a 10.16\,mm slit at an equivalence ratio of 0.7. The DNS uses the detailed mechanism of Li et al.\ \cite{li2004updated} and mixture-averaged transport including the Soret effect, with the numerical method of Pedro-Beltran et al.\ \cite{pedrobeltran2026impact}. The grid resolves the flame front with at least 15 cells, and no turbulence or combustion model is used. Unburnt gas enters through a channel in a wall, and the channel inlet is non-reflecting. The flame is self-excited. Its flanks wrinkle, and cusps travel along them. A finite-volume solver computes the reacting flow, while DG solvers compute the sound radiated by the same flame realization with different sources: the exact residual and single source terms using APE-4 and APE-VD. The DG elements have size 0.39\,mm and polynomial degree 3. The record spans 10.36\,ms, of which the first 1.2\,ms are discarded. For APE-4, a longer record of 50\,ms of the same flame is divided into ten overlapping segments of 9.15\,ms. The far field is sampled by 48 microphones on arcs of 0.30 and 0.60\,m, at least $30^\circ$ from the flame axis. The DNS reference is the pressure recorded at the same microphones within the finite-volume domain of the coupled simulations. The finite-volume domain is a half disc of radius 1.55\,m above the wall, closed by a non-reflecting boundary. The DG domain extends $\pm3$\,m along the wall and 5.1\,m above it, with radiation boundary conditions on its outer edges.

The caption of Table~\ref{tab:orders} lists the parameters for this flame. The flame is compact, with $kL \approx 0.3$, and the flame front is thin, with $k\delta \approx 1/300$. Figure~\ref{fig:kappa} shows the stiffness ratio $\kappa$ of this flame, computed from the DNS mean with the two-state estimate of $\Kt$. The stiffness ratio vanishes outside the flame brush (Fig.~\ref{fig:kappa}a) and remains below the thin-front limit within it (Fig.~\ref{fig:kappa}b). It is smallest at the flame base, where the flame front moves only slightly. For these parameters, $R_p$, the mean-flow terms, and the momentum sources are about 20\,dB or more below the volume source. The single terms of the group are approximately 0.2, such that they are not small.

\begin{pfigure}\centering
\includegraphics[width=\textwidth]{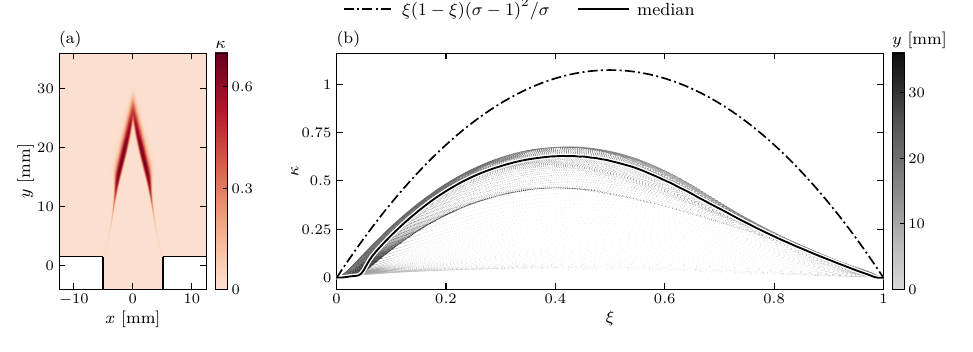}
\caption{Stiffness ratio $\kappa = (\rb\cb - \Kt)/\Kt$, with the two-state estimate of $\Kt$, of the lean hydrogen--air slit flame, $\phi = 0.7$, from the DNS mean. (a) $\kappa$ near the slit (slit walls in black). (b) $\kappa$ against the normalized mean density $\xi$ for the finite-volume cells of (a). Each dot is one cell, shaded by its height $y$; the cells at one height form one curve. Black line: conditional median. Dash-dotted line: thin-front limit $\xi(1-\xi)(\sigma-1)^2/\sigma$ of \eqref{eq:kappamax}, with $\sigma = 6.1$.}\label{fig:kappa}
\end{pfigure}

The comparison uses band transfer functions relative to the DNS. Let $X$ and $X_\mathrm{DNS}$ denote the Fourier transforms of the source-radiated and DNS pressures. Then, $H =  \sum X X^*_\mathrm{DNS} / \sum |X_\mathrm{DNS}|^2$, where the sums extend over the 48 microphones and the frequencies within a band. The spectra use a Hann window from 1.2\,ms to the end of the record. The gain is $|H|$ in decibels, and the phase is $\arg H$. The range from 150 to 3200\,Hz contains 97\,\% of the DNS energy.

Using the collocated form, none of the DG solutions exhibits unstable growth over the full duration of any flame record in this study. This provides numerical evidence of stability on the hierarchical grid, which is not covered by the proofs cited in Section~\ref{sec:solver}.

\subsection{Single sources}
In Fig.~\ref{fig:single}, the DNS solution of the conservation equations is compared with the solutions of the APE-4 and APE-VD formulations for the dilatation source $q_{e,I}$ alone. This term is identical in the APE-4 pressure source \eqref{eq:apep} and in the flow-variable form \eqref{eq:SpA} of APE-VD. APE-VD reproduces the DNS result to within 0.3\,dB and $2^\circ$ in every octave band (Fig.~\ref{fig:single}b,c). This agreement also holds over shorter sub-records and at each microphone separately. The error energy remains at about $-30$\,dB or below (Fig.~\ref{fig:single}d). Each single term radiated by APE-VD agrees with the DNS directivity. Its gain and phase relative to the DNS are independent of the observation angle. Using APE-4, the same source is several decibels too loud and tens of degrees out of phase. The deviation is largest at low frequency. In the lowest octave, it ranges from 5 to 13\,dB over the record segments (Fig.~\ref{fig:single}b,c). Note that the magnitude of this error exceeds that of the DNS signal itself.

Using the exact residual as the source, the hybrid approach reproduces the DNS within 0.1\,dB. This agreement holds by construction on any grid.

A source radiated alone lacks the terms of $q_{e,III}$ and $q_{m,II}$ that restore the jump conditions (Section~\ref{sec:problem}). Therefore, the first two consequences derived in Section~\ref{sec:problem} apply to it, and they account for the APE-4 error. By the first consequence, a pressure source radiated alone by APE-4 injects mass at a rate $\dot m = \int S_p/\cb\,\dd\bm x$. Outside the flame, part of this mass flow radiates as a compact source at the wall, while the remainder propagates through the channel as a plane wave. Owing to the second consequence, APE-4 overpredicts the pressure at the channel mouth by a factor of $\rho_u/\rho_b$, and hence overpredicts the amplitude of the channel wave by the same factor. The far field is then
\begin{equation}
\hat p = \frac{\omega}{4}\,\frac{\dot m\,g}{1+Y} ,\qquad Y = \frac{\omega\, w\,\rho_u \langle g\rangle}{4\rho_b c_u} ,
\label{eq:apemodel}
\end{equation}
where $g$ is the two-dimensional Green function of the source and its image in the wall, $w$ is the slit width, and $\langle g\rangle$ is the mean of $g$ over the slit exit. The physical solution has the same form, with the mass rate of the complete set and $Y\rho_b/\rho_u$ replacing $Y$. The ratio of the two solutions predicts the error of a single APE-4 term from its source field, without a fitted constant. For $q_{e,I}$, the model reproduces the measured gain within a fraction of a decibel in every octave and record segment, and the phase within a few degrees below 1.6\,kHz (Fig.~\ref{fig:process}a,b). Over a long time record, density weighting causes APE-4 to overpredict the sound pressure level due to this term by 5 to 9\,dB. Leakage into the channel reduces the pressure level by 1 to 6\,dB, with larger reductions at higher frequencies, and accounts for most of the phase error. The channel response confirms this mechanism. Relative to the far field, APE-VD reproduces the channel sound, whereas APE-4 overestimates it by a factor approximately equal to the density ratio. For the heat-release source $q_{e,H}$ radiated alone, for example, the overestimate is a factor of 6.3, and the density ratio is 6.1. The two effects differ in their generality. The density weighting follows from the first consequence and therefore appears for any burner. The leakage, in contrast, follows from the second and requires a path through which the excess pressure on the unburnt side can drive an acoustic wave, such as the open supply channel of the present burner.

Using APE-VD, the dilatation source can be further decomposed into contributions from individual physical processes in the flame. To this end, each process term $\Kt\theta_k'$ of the process form \eqref{eq:Sprocess} was radiated by its own DG simulation in a separate investigation. Two small terms complement the set. The term $q_R$ results from the rescaling that ensures that the sum of the species diffusion fluxes is zero, while $q_X$ is the part of $q_{e,I}$ not accounted for by any of the process terms. Together, the terms recover $q_{e,I}$ to round-off (Fig.~\ref{fig:process}c). Heat release determines the acoustic pressure amplitude, while molar change reduces it by approximately ten percent. Using heat release alone, whether expressed as $q_{e,H}$ or $\Kt\theta_H'$, therefore leads to an overprediction of the sound pressure level by 0.4 to 0.6\,dB. The remaining processes each contribute a few percent of opposite signs, such that they nearly cancel overall (Fig.~\ref{fig:process}d). The radiated share of each process is close to that of its volume integral in the DNS. Using APE-VD, each process radiates as a volume source and can be interpreted separately.

\begin{pfigure}\centering
\includegraphics[width=\textwidth]{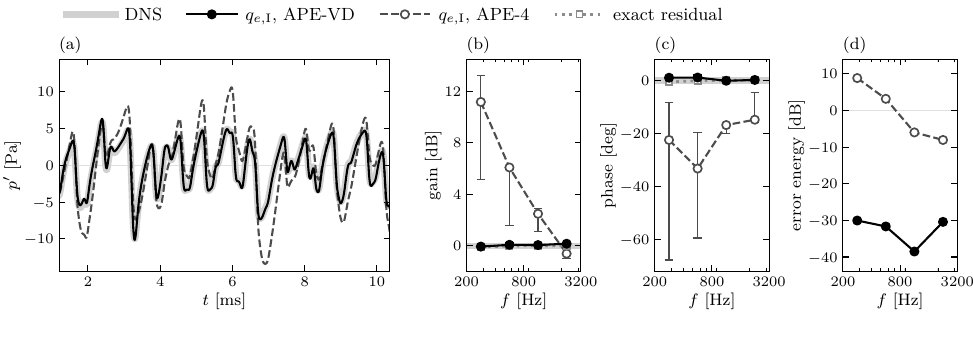}
\caption{Dilatation source radiated alone, lean hydrogen--air slit flame, $\phi = 0.7$. (a) Acoustic pressure at $r = 0.30$\,m, $60^\circ$ from the axis: DNS, and $q_{e,I}$ radiated alone by APE-VD and by APE-4. (b) Gain and (c) phase of the band transfer functions against the DNS over the 48 microphones, for the plotted record; squares: exact residual radiated by APE-VD. Bars: range over record segments, for APE-4 over segments of 9.15\,ms of a 50\,ms record, for APE-VD over sub-records of half and a third of the plotted record with at least two frequency samples per octave; the APE-VD bars are smaller than the symbols. (d) Normalized error energy $\sum |X - X_\mathrm{DNS}|^2 / \sum |X_\mathrm{DNS}|^2$ per octave, plotted record.}\label{fig:single}
\end{pfigure}

\begin{pfigure}\centering
\includegraphics[width=\textwidth]{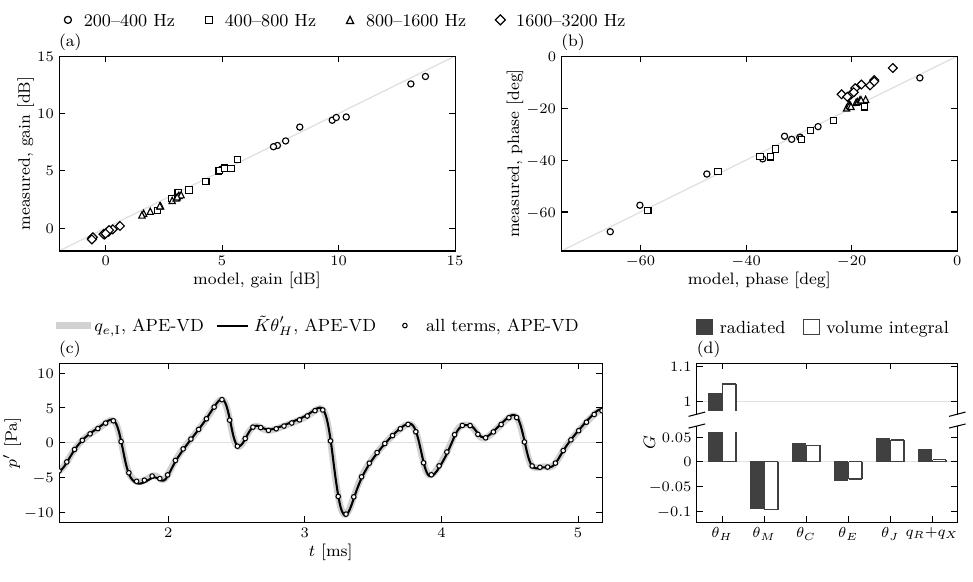}
\caption{Interpretation of single sources using the two operators. (a) Gain and (b) phase of $q_{e,I}$ radiated by APE-4 relative to the DNS: measured against the model \eqref{eq:apemodel}, in ten segments of 9.15\,ms of a 50\,ms record and four octave bands. Lines in (a), (b): equality. (c), (d) $q_{e,I}$ split into the terms of the process form \eqref{eq:Sprocess}, using APE-VD, each term radiated by its own DG simulation: the process terms $\Kt\theta_k'$ of \eqref{eq:thetas}, $q_R$ from the rescaling that ensures that the sum of the species diffusion fluxes is zero, and $q_X$, the part of $q_{e,I}$ that no process term contains. (c) Pressure at $r = 0.30$\,m, $60^\circ$ from the axis, from 1.2 to 5.18\,ms: $q_{e,I}$, the heat-release term $\Kt\theta_H'$, and the sum of all terms. (d) In-phase gain $G_k = \mathrm{Re}\sum X_k X^*_{e,I} / \sum |X_{e,I}|^2$ of each term against $q_{e,I}$, over 150 to 3200\,Hz and the 48 far microphones. The sum of the gains is one. Filled columns: radiated; open columns: from the volume integrals of the terms in the DNS.}\label{fig:process}
\end{pfigure}

\subsection{Complete decomposition}
In Section~\ref{sec:orders}, it is shown that the source terms other than $q_{e,I}$ are meaningful only when considered as a group. To test this result, the flow-variable form (\ref{eq:SuA}, \ref{eq:SpA}) is divided into four groups, each radiated by a separate DG simulation over the first 5.18\,ms of the record (Fig.~\ref{fig:closure}). The four groups are the unchanged APE-4 sources $\mathcal P$, the remainders $\mathcal R$, the stiffness correction $\mathcal K$, and the mean-flow terms $\mathcal U$. The reference is the exact solution, i.e., the DG solution with the exact residual as the source. It is recorded at 180 microphones at $r \le 1.4$\,m and at 35 probes at $r = 2.8$\,m, which lie outside the finite-volume domain. The closure error is $\varepsilon = \mathrm{rms}(\mathrm{sum} - \mathrm{exact})/\mathrm{rms}(\mathrm{exact})$. The flow-variable form is algebraically exact, but the radiated set omits $q_{m,III}$ and $q_\tau$, which are negligible according to Table~\ref{tab:orders}. The difference from the exact solution therefore arises from both neglecting these terms and numerical error. Together, the four groups reproduce the exact solution with $\varepsilon = 4.6\,\%$ near the flame and $1.1\,\%$ in the far field (Fig.~\ref{fig:closure}c). The remainders and the stiffness correction shift the far-field level by approximately $+4$ and $-3$\,dB, respectively. Neither closes the set alone. Together, they supply what $\mathcal P$ misses (Fig.~\ref{fig:closure}b) and reduce the error from $40\,\%$ to $6\,\%$ near the flame and to $2\,\%$ in the far field (Fig.~\ref{fig:closure}c). The mean-flow terms add a small, slowly varying correction of approximately $3\,\%$ of the exact solution near the flame and $1\,\%$ in the far field (Fig.~\ref{fig:closure}b).

The two forms of the source in Section~\ref{sec:solution} serve different purposes. The process form has no group. Each term is one process, and its radiated share is close to that of its volume integral. The in-phase gains of all terms add up in magnitude to 1.26, against 1 for their sum (Fig.~\ref{fig:process}d). In the flow-variable form, in contrast, the remainders and the stiffness correction shift the far-field level by approximately $+4$ and $-3$\,dB and are meaningful only together. The flow-variable form, however, has two practical advantages. First, its terms require only the flow variables, whereas the process terms also need the production rates, the diffusion fluxes, and the transport properties of the flow solver, consistent with its transport model. Second, every term of the flow-variable form is defined on its own, such that the closure of the set against the exact solution is an independent check. In the process form, by contrast, closure holds by construction, since $q_X$, which amounts to about 2\,\% of $q_{e,I}$, is defined as the part of $q_{e,I}$ not accounted for by any of the other process terms. This supports the distinction made in Section~\ref{sec:solution}. That is, the process form serves to interpret the radiated sound, while the flow-variable form provides an independent check of the closure of the source set.

\begin{pfigure}\centering
\includegraphics[width=\textwidth]{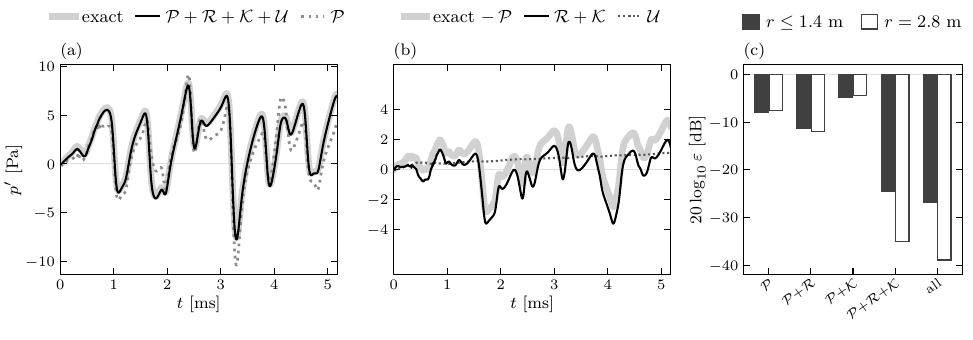}
\caption{Decomposed sources of APE-VD in flow-variable form (\ref{eq:SuA}, \ref{eq:SpA}), first 5.18\,ms; each group radiated by its own DG simulation. All curves are DG solutions started from the same state, such that no initial interval is discarded. Groups: the unchanged APE-4 sources $\mathcal P = \{q_c, q_{e,I}, q_{e,II}, q_{ce}, q_{m,I}\}$, the remainders $\mathcal R = \{q_{e,III}^{\mathrm{VD}}, q_{m,II}^{\mathrm{VD}}\}$, the stiffness correction $\mathcal K = \{q_K\}$, and the mean-flow terms $\mathcal U = \{q_{\bar u,p}, q_{\bar u,u}\}$; $q_{m,III}$ and $q_\tau$ are neglected (Table~\ref{tab:orders}). (a) Pressure at $r = 0.30$\,m, $60^\circ$: exact residual, complete set $\mathcal{P+R+K+U}$, and $\mathcal P$ alone. (b) The same microphone: the part that $\mathcal P$ misses, exact $-\,\mathcal P$, together with $\mathcal{R+K}$ and $\mathcal U$, on a pressure scale of its own. (c) Closure error $\varepsilon = \mathrm{rms}(\mathrm{sum} - \mathrm{exact})/\mathrm{rms}(\mathrm{exact})$ of partial sums, shown as $20\log_{10}\varepsilon$; filled columns: 180 microphones at $r \le 1.4$\,m; open columns: 35 probes at $r = 2.8$\,m.}\label{fig:closure}
\end{pfigure}

\section{Conclusions}
Across a flame front, the APE-4 operator enforces continuity of the mass flux and the pressure divided by the mean density. Therefore, the physical jump conditions enter only through two source terms involving the perturbation of the reacting flow at the flame front. When radiated alone, a pressure source acts as a mass source at the local density, and the hot gas appears acoustically hard to sound entering from the unburnt side. The resulting bias of several decibels may explain two findings of earlier analyses. Heat release alone appeared insufficient to account for the radiated sound, and source terms of comparable magnitude partly canceled one another. As for the second finding, the source terms that restore the jump conditions must be equal in magnitude to the bias they remove (Section~\ref{sec:problem}). In addition, the remaining APE-4 pressure terms are components of the dilatation source. Their individual acoustic contributions are large, but their sum is small (Section~\ref{sec:orders}). A model based on the two jump conditions predicts this bias in single-source radiation directly from the source field.

In contrast, the classical variable-density operator enforces the jump conditions of a contact surface. Using this operator on the left-hand side of the APEs, together with the corresponding exact sources, yields the APE-VD formulation, which eliminates the bias. Retaining the mean-flow terms in their original APE-4 form renders the equations unstable at density fronts with tangential mean flow, irrespective of the discretization. Therefore, they must either remain outside of the operator or be written in a form that prevents the feedback between sound and vorticity, such as the momentum form of Schmitt and Pitsch \cite{schmitt2015reactive}. The accuracy of that form at flame fronts with mean flow remains to be examined. Radiated by APE-VD with the mean-flow terms outside of the operator, the dilatation source alone reproduces the sound of a lean hydrogen flame within 0.3\,dB and $2^\circ$ in every octave band across record segments and microphones. In the flow-variable form, the remaining sources are meaningful only as a group. In the process form, these terms do not appear, and each physical process in the flame can be interpreted separately. The process form is therefore suited to the physical interpretation of the source decomposition. The flow-variable form, which requires only the flow variables, provides an independent check of whether a source set is closed.

Within the APE framework, the APE-VD formulation retains the exact source set derived from the reacting flow equations. Therefore, single sources can be radiated and compared. Terms omitted from the first-order operator, including the mean-flow terms and the stiffness correction, enter as sources whose acoustic effect can be quantified.

These results show where the choice between the APE-4 and APE-VD operators matters. The APE-4 formulation is exact when all source terms are retained. Moreover, at rest in a medium of uniform density, the operators of APE-4 and APE-VD coincide. In contrast, APE-4 introduces a bias when sound from single sources or incomplete sets propagates through a region where the mean density changes by a large factor over a distance small relative to the wavelength. Such density variations can arise from changes in temperature or composition. APE-VD, however, accounts for sound convection through its source terms. Its operator thus omits propagation effects of the order of the Mach number. Therefore, it is suited to low-Mach flows. The flames considered in this study are two-dimensional and laminar. Although the APE-VD operator does not rely on either restriction, turbulent and three-dimensional flames remain to be tested. Among the existing APE formulations, the single-source analysis in this study is limited to APE-4. The APE-RF formulation \cite{bui2007acoustic} will be examined in the same way in future work.

\section*{CRediT authorship contribution statement}
B. Pedro-Beltran: Conceptualization, Methodology, Software, Validation, Formal analysis, Data curation, Visualization, Writing -- original draft. Z. Shahin: Writing -- review \& editing. S. Herff: Writing -- review \& editing. M. Meinke: Writing -- review \& editing, Supervision, Resources. D. Krug: Writing -- review \& editing, Supervision. W. Schr\"{o}der: Writing -- review \& editing, Resources, Project administration, Supervision, Funding acquisition.

\section*{Declaration of competing interest}
The authors declare that they have no known competing financial interests or personal relationships that could have appeared to influence the work reported in this paper.

\section*{Acknowledgements}
The authors gratefully acknowledge the funding of the Deutsche Forschungsgemeinschaft (DFG, German Research Foundation) under grant number SCHR 309/81-1 and grant number IRTG 2983 (Hy-Potential: Hydrogen - Fundamentals of Production, Storage \& Transport, Applications, and Economy). Computational resources were provided by the Gauss Centre for Supercomputing e.V. (www.gauss-centre.eu), enabling access to the JUPITER supercomputer at the J\"{u}lich Supercomputing Centre (JSC).

\bibliographystyle{elsarticle-num}
\bibliography{references}
\end{document}